\documentclass[11pt]{elsarticle}
\usepackage{amsmath,amssymb,amsthm}
\usepackage{natbib}
\usepackage{graphicx}
\usepackage{tikz}
\usepackage{enumerate}
\usepackage{float}
\usepackage{caption}
\usepackage{needspace}
\usepackage{lmodern}
\usepackage{hyperref}
\hypersetup{
  colorlinks=true,
  linkcolor=blue,
  citecolor=blue,
  urlcolor=blue,
  pdftitle={Characterizations of additive generators of uninorms on bounded lattices},
  pdfauthor={Yaru Sun and Longchun Wang}
}

\numberwithin{equation}{section}

\theoremstyle{plain}
\newtheorem{theorem}{Theorem}[section]
\newtheorem{lemma}[theorem]{Lemma}

\theoremstyle{definition}
\newtheorem{definition}[theorem]{Definition}
\newtheorem{remark}[theorem]{Remark}
\newtheorem{example}[theorem]{Example}

\DeclareMathOperator{\Ran}{Ran}
\newcommand{\case}[1]{\par\smallskip\noindent\textbf{Case #1}}

\renewcommand{\arraystretch}{1.5}

\makeatletter
\def\ps@pprintTitle{%
  \let\@oddhead\@empty
  \let\@evenhead\@empty
  \def\@oddfoot{\reset@font\hfil\thepage\hfil}
  \let\@evenfoot\@oddfoot}
\makeatother

\begin{document}

\begin{frontmatter}

\title{Characterizations of additive generators of uninorms on bounded lattices\tnoteref{t1}}

\tnotetext[t1]{This work is supported by the National Natural Science
Foundation of China (No.~12571498).}

\author[1]{Yaru Sun}
\address[1]{School of Mathematical Sciences, Qufu Normal University, Qufu,
Shandong, 273165, China}
\ead{13853081083@163.com}

\author[1]{Longchun Wang\texorpdfstring{\corref{cor1}}{}}
\ead{longchunw@163.com}
\cortext[cor1]{Corresponding author.}

\begin{abstract}
We study a construction of uninorms on bounded lattices using additive
generators, for which He and Wang gave sufficient conditions. Under a
condition on sums of generator values, denoted by \textup{(H1)}, we
establish necessary and sufficient conditions for the resulting operation
to be a uninorm. An example shows that, on a finite bounded lattice, the
class of uninorms covered by this characterization properly contains that
obtained by the same construction under He and Wang's sufficient
conditions. Assuming the pseudo-inverse exists on the extended real line,
we then characterize when the same operation is a uninorm without imposing
\textup{(H1)}. For bounded chains, this characterization reduces to one
identity involving the generator and its pseudo-inverse.
Another example on a finite chain shows that the construction can yield a
uninorm from a generator that does not satisfy \textup{(H1)}, and that
this uninorm cannot be obtained by the same construction from any
generator satisfying \textup{(H1)}.
\end{abstract}


\end{frontmatter}

\section{Introduction}

Triangular norms (t-norms) and triangular conorms
(t-conorms) are two fundamental classes of aggregation
operations on the unit interval $[0,1]$, with neutral
elements $1$ and $0$, respectively. They are used in many
areas, including probability theory
\cite{SchweizerSklar2005}, fuzzy logic
\cite{EstevaGodo2001}, and the generalized theory of measures
and integrals \cite{Weber1984}. Uninorms, introduced by Yager
and Rybalov \cite{YagerRybalov1996}, generalize t-norms and
t-conorms by allowing the neutral element to be an arbitrary
element of $[0,1]$. They have applications in expert systems
\cite{DeBaetsFodor1999} and group decision making \cite{Yager2002}.

Kara\c{c}al and Mesiar \cite{KaracalMesiar2015} extended the
study of uninorms from the unit interval to bounded lattices.
Since then, various results have been obtained concerning the
characterization and construction of uninorms on bounded
lattices; see, for example,
\cite{Cayli2016,Cayli2017,DanHuQiao2019}. In particular,
Dan et al.~\cite{DanHuQiao2019} gave constructions under
additional conditions on the neutral element, while
Mesiarov\'a-Zem\'ankov\'a et al.~\cite{Mesarova2024}
characterized idempotent uninorms on bounded lattices in which
every element is comparable with the neutral element. More
recently, \c{C}ayl{\i} et al.~\cite{CayliKurtulusBaser2026}
studied constructions of uninorms on bounded lattices using
uninorms defined on their sublattices. Zhang et al.~\cite{ZhangEtAl2021}
studied lattice versions of $\mathcal{U}_{\min}$ and $\mathcal{U}_{\max}$,
while Zheng and Qiao~\cite{ZhengQiao2026} considered broader classes
$\mathcal{U}_{\mathrm{top}}$ and $\mathcal{U}_{\mathrm{bot}}$.

Additive generators provide a way to study aggregation
operations through addition and pseudo-inverses. Sun and Liu
\cite{SunLiu2021} investigated additive generators of t-norms
and t-conorms on bounded lattices. Subsequently, He and Wang
\cite{HeWang2021} proposed methods for constructing
uninorms on bounded lattices by using injective increasing
functions and their pseudo-inverses. Liang and Wang
\cite{LiangWang2025} further studied constructions of
2-uninorms on bounded lattices using additive generators, with
uninorms obtained as particular cases. Xiu and Zheng
\cite{XiuZheng2026} investigated constructions of uninorms on
complete lattices by means of monotone functions and their
pseudo-inverses.

He and Wang \cite{HeWang2021} gave sufficient conditions for a
construction using additive generators to yield a uninorm. This raises
the question of whether these conditions are necessary and, more
generally, when the resulting operation is a uninorm. We first retain
their condition on sums of generator values, denoted here by
\textup{(H1)}, which
ensures that the pseudo-inverse values used in the construction are
well-defined. Under this condition, Theorem~\ref{Th3.1} gives necessary
and sufficient conditions for the resulting operation to be a uninorm.
Example~\ref{Ex3.2} and Remark~\ref{rem:Ex3.2} show that, on the lattice
in the example, the class of uninorms covered by Theorem~\ref{Th3.1}
properly contains the class obtained by the same construction under the
sufficient conditions of Theorem~\ref{Th2.8}.

We then consider the same construction without imposing \textup{(H1)},
assuming that the pseudo-inverse exists on the extended real line.
Theorem~\ref{Th4.4} gives necessary and sufficient conditions for the
resulting operation to be a uninorm. We also show that 
condition \textup{(H3)} of Theorem~\ref{Th2.8} remains necessary even
without assuming \textup{(H1)}. Example~\ref{Ex4.5} shows that the
operation can be a uninorm even when \textup{(H1)} fails. On bounded
chains, including the unit interval, Theorem~\ref{in4.6} reduces the
characterization to one identity required when the generator values are
all nonnegative or all nonpositive. On the
unit interval, whenever the resulting operation is a uninorm, it belongs
to the class $\mathcal{U}_{\min}$ \cite{FodorDeBaets2002}.
Example~\ref{ex:chain-strict} further shows that, on a finite chain, the
class of uninorms covered by Theorem~\ref{in4.6} properly contains the
class covered by Theorem~\ref{Th3.1}.

The paper is organized as follows. Section~2 presents the
preliminaries. Section~3 considers the construction under condition
\textup{(H1)}, while Section~4 studies it without this condition and
also treats the case of bounded chains.

\section{Preliminaries}

For a subset $A$ of a poset $(P,\leq)$, we write $\inf A$ for its greatest lower bound,
whenever it exists. For $a,b\in P$, we write
$a<b$ if $a\le b$ and $a\ne b$. The relations $\ge$ and $>$
are defined dually.
A \emph{lattice} is a partially ordered set in which every pair of elements
has a greatest lower bound and a least upper bound. A \emph{bounded lattice}
is a lattice with a bottom element $0_L$ and a top element $1_L$
\cite{Birkhoff1967,DaveyPriestley2002}.

For $a,b\in L$, we write $a\parallel b$ if $a$ and $b$ are incomparable, and
$a\nparallel b$ otherwise. For $a\le b$, write $[a,b]=\{x\in L:a\le x\le b\}$.
A \emph{chain} is a poset in which every two elements are comparable.

\begin{definition}[\cite{SunLiu2021}]
	Let $P$ and $Q$ be posets, and let $f:P\to Q$ be a
	non-constant injective increasing function. Denote the range
	of $f$ by $\Ran(f)=\{f(x):x\in P\}$. If
	$\inf\{x\in P:f(x)>y\}$ exists for every
	$y\in Q\setminus\Ran(f)$, then the function
	$f^{(-1)}:Q\to P$ defined by
	\begin{equation}\label{eq:2.1}
		f^{(-1)}(y)=
		\begin{cases}
			\inf\{x\in P:f(x)>y\}, & y\notin\Ran(f),\\
			f^{-1}(y), & y\in\Ran(f),
		\end{cases}
	\end{equation}
	is called the pseudo-inverse of $f$.
\end{definition}

In what follows, we also use the notation $f^{(-1)}(y)$ for an
individual element $y\in Q$ whenever the corresponding expression
in \eqref{eq:2.1} is well-defined. Thus, the existence of
$f^{(-1)}$ on the whole of $Q$ is not required when only such
individual values are considered.

\begin{definition}[\cite{KaracalMesiar2015}]
Let $L$ be a bounded lattice and $e\in L$. A binary operation $U:L^2\to L$
is called a \emph{uninorm on $L$ with neutral element $e$} if it is
commutative, associative, increasing in each variable, and satisfies
$U(x,e)=U(e,x)=x$ for all $x\in L$.
\end{definition}

   Let $0\in A\subseteq[-\infty,+\infty]$. Following He and
   Wang~\cite{HeWang2021}, for $a,b\in A\setminus\{0\}$, we call
   $a$ a summand of $b$ in $A$ if $b=a+c$ for some $c\in A$
   such that either $a>0$ and $c\ge 0$, or $a<0$ and $c\le 0$.

\begin{theorem}[\cite{HeWang2021}]\label{Th2.8}
Let $L$ be a bounded lattice with $e\in L\setminus\{0_L,1_L\}$,
and $f:L\to[-\infty,+\infty]$ be an injective increasing function with
$f(e)=0$. Suppose that the following conditions hold for all $x,y\in L$:
\begin{enumerate}
  \item[\textup{\textbf{(H1)}}] if $f(x),f(y)\ge 0$ or $f(x),f(y)\le 0$, then
  \[
  f(x)+f(y)\in\Ran(f)\cup(f(1_L),+\infty]\cup[-\infty,f(0_L));
  \]
  \item[\textup{\textbf{(H2)}}] if $f(x)$ and $f(y)$ have at least one same summand
  $f(z)\in\Ran(f)$ , then $x\nparallel y$;
  \item[\textup{\textbf{(H3)}}] if $f(x)<0<f(y)$ and $x<e$, then $x<y$.
\end{enumerate}
Define $U:L^2\to L$ by
\begin{equation}\label{eq:2.2}
U(x,y)=
\begin{cases}
f^{(-1)}\bigl(f(x)+f(y)\bigr),
& f(x),f(y)\ge 0 \text{ or } f(x),f(y)\le 0,\\[2mm]
f^{-1}\bigl(\min\{f(x),f(y)\}\bigr),
& f(x)<0<f(y) \text{ or } f(y)<0<f(x).
\end{cases}
\end{equation}
Then $U$ is a uninorm on $L$ with neutral element $e$.
\end{theorem}

In this paper, we call $f$ an additive generator of $U$
in the sense of \eqref{eq:2.2} whenever that operation is well-defined and
is a uninorm with neutral element $e$. In~\cite[Example~3.4]{HeWang2021}, He and Wang show that conditions
\textup{(H1)} and \textup{(H3)} alone do not guarantee that the operation in
\eqref{eq:2.2} is a uninorm. Thus, \textup{(H2)} cannot be omitted from
the sufficient conditions in Theorem~\ref{Th2.8}.

\section{A characterization under a restriction on sums of generator values}

In this section, under condition \textup{(H1)}, we characterize the operation
in \eqref{eq:2.2} by establishing a new set of necessary and sufficient
conditions for it to be a uninorm.
Example~\ref{Ex3.2} shows that, under \textup{(H1)}, this operation can be a
uninorm even when \textup{(H2)} is not satisfied.

\begin{theorem}\label{Th3.1}
Let $L$ be a bounded lattice with
$e\in L\setminus\{0_L,1_L\}$, and let
$f:L\to[-\infty,+\infty]$ be an injective increasing function
with $f(e)=0$. Suppose that $f$ satisfies condition \textup{(H1)} in
Theorem~\ref{Th2.8}. Define $U:L^2\to L$ by \eqref{eq:2.2}. Then $U$ is a uninorm
on $L$ with neutral element $e$ if and only if, for all
$x,y,z\in L$ with $x\le y$, the following conditions hold:
\begin{enumerate}
  \item[\textup{\textbf{(A1)}}] if $f(x),f(y),f(z)\le 0$, then
  $f^{(-1)}(f(x)+f(z))\le f^{(-1)}(f(y)+f(z))$;

  \item[\textup{\textbf{(A2)}}] if $f(x),f(y),f(z)\ge 0$, then
  $f^{(-1)}(f(x)+f(z))\le f^{(-1)}(f(y)+f(z))$;

  \item[\textup{\textbf{(A3)}}] if $f(x)<0\le f(y)$ and $f(z)>0$, then
  $x\le f^{(-1)}(f(y)+f(z))$;

  \item[\textup{\textbf{(A4)}}] if $f(x)\le 0<f(y)$ and $f(z)<0$, then
  $f^{(-1)}(f(x)+f(z))\le z$.
\end{enumerate}

\end{theorem}

\begin{proof}
\noindent$\boldsymbol{(\Leftarrow)}$ Assume that conditions \textup{(A1)}--\textup{(A4)} hold.
We show that $U$ is well-defined, commutative, associative, and increasing
in each variable, and that $e$ is its neutral element.

\noindent\textbf{(1) Well-definedness.} 

Let $x,y\in L$. 
Suppose first that $f(x)$ and $f(y)$ have opposite signs.
Since the expression in~\eqref{eq:2.2} is symmetric in
$x$ and $y$, we may assume that $f(x)>0>f(y)$, and thus
\[
U(x,y)=f^{-1}\bigl(\min\{f(x),f(y)\}\bigr)
=f^{-1}(f(y))=y\in L.
\]
Suppose now that $f(x),f(y)\ge 0$ or $f(x),f(y)\le 0$.
We verify that $f^{(-1)}(f(x)+f(y))$ exists. By condition \textup{(H1)},
\[
f(x)+f(y)\in
\Ran(f)\cup(f(1_L),+\infty]\cup[-\infty,f(0_L)).
\]
We distinguish the following three cases:
\begin{itemize}
  \item If $f(x)+f(y)\in\Ran(f)$, then by the injectivity of $f$,
  \[
  U(x,y)=f^{(-1)}(f(x)+f(y))=f^{-1}(f(x)+f(y))\in L.
  \]
  \item If $f(x)+f(y)\in(f(1_L),+\infty]$, then
  \[
  \{u\in L:f(u)>f(x)+f(y)\}=\varnothing,
  \]
  whose infimum in the bounded lattice $L$ is $1_L$. This shows that
  $U(x,y)=1_L\in L$.
  \item If $f(x)+f(y)\in[-\infty,f(0_L))$, then
  \[
  \{u\in L:f(u)>f(x)+f(y)\}=L,
  \]
  whose infimum is $0_L$. Consequently, $U(x,y)=0_L\in L$.
\end{itemize}

Hence $U:L^2\to L$ is well-defined.

\noindent\textbf{(2) Commutativity and neutral element.}

The definition of $U$ is symmetric in $x$ and $y$, so $U$ is commutative.
Since $f(e)=0$, for every $x\in L$ we have
\[
U(x,e)=f^{(-1)}(f(x)+f(e))=f^{(-1)}(f(x))=x.
\]
This shows that $e$ is a neutral element of $U$.

\noindent\textbf{(3) Monotonicity.}

Let $x,y,z\in L$ with $x\le y$. Since $f$ is increasing, $f(x)\le f(y)$. We
prove $U(x,z)\le U(y,z)$ by considering first the sign of $f(z)$, and then
the signs of $f(x),f(y)$.

\case{1.} $f(z)=0$.

Since $f$ is injective and $f(e)=0$, we have $z=e$. Thus
\[
U(x,z)=x\le y=U(y,z).
\]

\case{2.} $f(z)>0$.
\begin{itemize}
  \item If $f(x)\le f(y)<0$, then $f(x),f(y)<0<f(z)$. Hence, by the definition
  of $U$,
  \[
  \begin{aligned}
  U(x,z)&=f^{-1}(\min\{f(x),f(z)\})=f^{-1}(f(x))=x\\
  &\le y=f^{-1}(f(y))=U(y,z).
  \end{aligned}
  \]
  \item If $f(x)<0\le f(y)$, then
  \[
  U(x,z)=f^{-1}(\min\{f(x),f(z)\})=f^{-1}(f(x))=x,
  \]
  while $U(y,z)=f^{(-1)}(f(y)+f(z))$. It follows from condition \textup{(A3)} that
  \[
  U(x,z)=x\le f^{(-1)}(f(y)+f(z))=U(y,z).
  \]
  \item If $0\le f(x)\le f(y)$, then, as $f(x),f(y),f(z)\ge 0$, condition \textup{(A2)}
  yields
  \[
  U(x,z)=f^{(-1)}(f(x)+f(z))
  \le f^{(-1)}(f(y)+f(z))=U(y,z).
  \]
\end{itemize}

\case{3.} $f(z)<0$.
\begin{itemize}
  \item If $f(x)\le f(y)\le 0$, then $f(x),f(y),f(z)\le 0$, and condition \textup{(A1)}
  gives
  \[
  U(x,z)=f^{(-1)}(f(x)+f(z))
  \le f^{(-1)}(f(y)+f(z))=U(y,z).
  \]
  \item If $f(x)\le 0<f(y)$, then, by condition \textup{(A4)}, we obtain
  \[
  \begin{aligned}
  U(x,z)&=f^{(-1)}(f(x)+f(z))\le z\\
  &=f^{-1}(\min\{f(y),f(z)\})=U(y,z).
  \end{aligned}
  \]
  \item If $0<f(x)\le f(y)$, then $f(z)<0<f(x)\le f(y)$, hence
  \[
  \begin{aligned}
  U(x,z)&=f^{-1}(\min\{f(x),f(z)\})=z\\
  &=f^{-1}(\min\{f(y),f(z)\})=U(y,z).
  \end{aligned}
  \]
\end{itemize}

We have shown that $U(x,z)\le U(y,z)$ whenever $x\le y$. Moreover, the
commutativity of $U$ gives
\[
U(z,x)=U(x,z)\le U(y,z)=U(z,y).
\]
Thus $U$ is increasing in each variable.

\noindent\textbf{(4) Associativity.}

We prove $U(U(x,y),z)=U(x,U(y,z))$ for all $x,y,z\in L$.
If at least one of $x,y,z$ equals $e$, the identity holds because $e$ is
a neutral element of $U$. We may therefore assume that $x,y,z\ne e$.
Since $f$ is injective and $f(e)=0$, the values $f(x)$, $f(y)$, and
$f(z)$ are all nonzero. We consider the eight possible combinations of
their signs.

\case{1.} $f(x)>0$, $f(y)>0$, $f(z)>0$.

As $f(x),f(y),f(z)>0$, condition \textup{(H1)} gives
$f(x)+f(y),f(y)+f(z)\in\Ran(f)\cup(f(1_L),+\infty]$.
We distinguish the following four possibilities.
\begin{itemize}
  \item If both $f(x)+f(y)$ and $f(y)+f(z)$ belong to $\Ran(f)$, then, by the
  definition of $U$, we obtain
  \[
  \begin{aligned}
  U(U(x,y),z)
  &=U\bigl(f^{-1}(f(x)+f(y)),z\bigr)
  =f^{(-1)}(f(x)+f(y)+f(z))\\
  &=U\bigl(x,f^{-1}(f(y)+f(z))\bigr)
  =U(x,U(y,z)).
  \end{aligned}
  \]
  \item If $f(x)+f(y)\in(f(1_L),+\infty]$ and $f(y)+f(z)\in\Ran(f)$, then
  $U(x,y)=1_L$, so
  \[
  U(U(x,y),z)=U(1_L,z)=1_L.
  \]
  Note that $U(y,z)=f^{-1}(f(y)+f(z))$ and
  $f(x)+f(y)+f(z)\ge f(x)+f(y)>f(1_L)$. It follows that
  \[
  \begin{aligned}
  U(x,U(y,z))
  &=U\bigl(x,f^{-1}(f(y)+f(z))\bigr)\\
  &=f^{(-1)}(f(x)+f(y)+f(z))=1_L.
  \end{aligned}
  \]
  \item If $f(x)+f(y)\in\Ran(f)$ and $f(y)+f(z)\in(f(1_L),+\infty]$, then
  $U(y,z)=1_L$, and
  \[
  f(x)+f(y)+f(z)\ge f(y)+f(z)>f(1_L).
  \]
  As $U(x,y)=f^{-1}(f(x)+f(y))$, we obtain
  \[
  \begin{aligned}
  U(U(x,y),z)
  &=U\bigl(f^{-1}(f(x)+f(y)),z\bigr)
  =f^{(-1)}(f(x)+f(y)+f(z))\\
  &=1_L=U(x,1_L)=U(x,U(y,z)).
  \end{aligned}
  \]
  \item If both $f(x)+f(y)$ and $f(y)+f(z)$ belong to $(f(1_L),+\infty]$, then
  $U(x,y)=U(y,z)=1_L$, and
  \[
  U(U(x,y),z)=U(1_L,z)=1_L=U(x,1_L)=U(x,U(y,z)).
  \]
\end{itemize}

\case{2.} $f(x)<0$, $f(y)<0$, $f(z)<0$.

By condition \textup{(H1)},
$f(x)+f(y),f(y)+f(z)\in[-\infty,f(0_L))\cup\Ran(f)$.
We distinguish the following four possibilities.
\begin{itemize}
  \item If both $f(x)+f(y)$ and $f(y)+f(z)$ belong to $\Ran(f)$, then, by the
  definition of $U$, 
  \[
  \begin{aligned}
  U(U(x,y),z)
  &=U\bigl(f^{-1}(f(x)+f(y)),z\bigr)
  =f^{(-1)}(f(x)+f(y)+f(z))\\
  &=U\bigl(x,f^{-1}(f(y)+f(z))\bigr)
  =U(x,U(y,z)).
  \end{aligned}
  \]
  \item If $f(x)+f(y)\in\Ran(f)$ and $f(y)+f(z)\in[-\infty,f(0_L))$, then we have
  $U(y,z)=0_L$, and
  $f(x)+f(y)+f(z)\le f(y)+f(z)<f(0_L)$. Since $U(x,y)=f^{-1}(f(x)+f(y))$,
 it follows that
  \[
  \begin{aligned}
  U(U(x,y),z)
  &=U\bigl(f^{-1}(f(x)+f(y)),z\bigr)
  =f^{(-1)}(f(x)+f(y)+f(z))\\
  &=0_L=U(x,0_L)=U(x,U(y,z)).
  \end{aligned}
  \]
  \item If $f(x)+f(y)\in[-\infty,f(0_L))$ and $f(y)+f(z)\in\Ran(f)$, then we obtain
  $U(x,y)=0_L$, and
  $f(x)+f(y)+f(z)\le f(x)+f(y)<f(0_L)$. As
  $U(y,z)=f^{-1}(f(y)+f(z))$, 
  \[
  \begin{aligned}
  U(x,U(y,z))
  &=U\bigl(x,f^{-1}(f(y)+f(z))\bigr)
  =f^{(-1)}(f(x)+f(y)+f(z))\\
  &=0_L=U(0_L,z)=U(U(x,y),z).
  \end{aligned}
  \]
  \item If both $f(x)+f(y)$ and $f(y)+f(z)$ belong to $[-\infty,f(0_L))$, then
  $U(x,y)=U(y,z)=0_L$, and
  \[
  U(U(x,y),z)=U(0_L,z)=0_L=U(x,0_L)=U(x,U(y,z)).
  \]
\end{itemize}

\case{3.} $f(x)<0$, $f(y)>0$, $f(z)>0$.

Since $f(x)<0<f(y)$, the definition of $U$ gives
\[
\begin{aligned}
U(U(x,y),z)
&=U\bigl(f^{-1}(\min\{f(x),f(y)\}),z\bigr)\\
&=U(x,z)=f^{-1}(\min\{f(x),f(z)\})=x.
\end{aligned}
\]
On the other hand, by condition \textup{(H1)},
$f(y)+f(z)\in\Ran(f)\cup(f(1_L),+\infty]$.

\begin{itemize}
  \item If $f(y)+f(z)\in\Ran(f)$, then $U(y,z)=f^{-1}(f(y)+f(z))$. As
  $f(x)<0<f(y)+f(z)$,
  \[
  \begin{aligned}
  U(x,U(y,z))
  &=U\bigl(x,f^{-1}(f(y)+f(z))\bigr)\\
  &=f^{-1}(\min\{f(x),f(y)+f(z)\})=f^{-1}(f(x))=x,
  \end{aligned}
  \]
  and hence $U(x,U(y,z))=U(U(x,y),z)$.
  \item If $f(y)+f(z)\in(f(1_L),+\infty]$, then $U(y,z)=1_L$, and
  \[
  U(x,U(y,z))
  =U(x,1_L)=f^{-1}(\min\{f(x),f(1_L)\})=f^{-1}(f(x))=x,
  \]
  which is also equal to $U(U(x,y),z)$.
\end{itemize}

\case{4.} $f(x)>0$, $f(y)>0$, $f(z)<0$.

By the commutativity of $U$, this case follows from Case 3 applied to the
triple $(z,y,x)$.

\case{5.} $f(x)<0$, $f(y)<0$, $f(z)>0$.

Since $f(y)<0<f(z)$, the definition of $U$ yields
\[
U(x,U(y,z))
=U\bigl(x,f^{-1}(\min\{f(y),f(z)\})\bigr)=U(x,y).
\]
By condition \textup{(H1)}, $f(x)+f(y)\in\Ran(f)\cup[-\infty,f(0_L))$.

\begin{itemize}
  \item If $f(x)+f(y)\in\Ran(f)$, then $U(x,y)=f^{-1}(f(x)+f(y))$. As
  $f(x)+f(y)<0<f(z)$,
  \[
  \begin{aligned}
  U(U(x,y),z)
  &=U\bigl(f^{-1}(f(x)+f(y)),z\bigr)\\
  &=f^{-1}(\min\{f(x)+f(y),f(z)\})
  =f^{-1}(f(x)+f(y))=U(x,y),
  \end{aligned}
  \]
  and hence $U(U(x,y),z)=U(x,U(y,z))$.
  \item If $f(x)+f(y)\in[-\infty,f(0_L))$, then $U(x,y)=0_L$, and
  \[
  \begin{aligned}
  U(U(x,y),z)
  &=U(0_L,z)=f^{-1}(\min\{f(0_L),f(z)\})=f^{-1}(f(0_L))\\
  &=0_L=U(x,y)=U(x,U(y,z)).
  \end{aligned}
  \]
\end{itemize}

\case{6.} $f(x)>0$, $f(y)<0$, $f(z)<0$.

By the commutativity of $U$, this case follows from Case 5 applied to the
triple $(z,y,x)$.

\case{7.} $f(x)>0$, $f(y)<0$, $f(z)>0$.

Since $f(y)<0<f(x),f(z)$, the definition of $U$ yields
\[
\begin{aligned}
U(U(x,y),z)
&=U\bigl(f^{-1}(\min\{f(x),f(y)\}),z\bigr)\\
&=U(y,z)=f^{-1}(\min\{f(y),f(z)\})=y,
\end{aligned}
\]
while
\[
\begin{aligned}
U(x,U(y,z))
&=U\bigl(x,f^{-1}(\min\{f(y),f(z)\})\bigr)\\
&=U(x,y)=f^{-1}(\min\{f(x),f(y)\})=y.
\end{aligned}
\]
Thus $U(U(x,y),z)=U(x,U(y,z))$.

\case{8.} $f(x)<0$, $f(y)>0$, $f(z)<0$.

Since $f(x),f(z)<0<f(y)$, we have
\[
\begin{aligned}
U(U(x,y),z)
&=U\bigl(f^{-1}(\min\{f(x),f(y)\}),z\bigr)=U(x,z)\\
&=U\bigl(x,f^{-1}(\min\{f(y),f(z)\})\bigr)=U(x,U(y,z)).
\end{aligned}
\]

To sum up, $U$ is a uninorm on $L$ with neutral
element $e$.

$\boldsymbol{(\Rightarrow)}$ Assume that $U$ is a uninorm on $L$. For any
$x,y,z\in L$ with $x\le y$, the monotonicity of $U$ yields
\[
U(x,z)\le U(y,z).
\]
We show that conditions \textup{(A1)}--\textup{(A4)} hold.

If $f(x),f(y),f(z)\le 0$ or $f(x),f(y),f(z)\ge 0$, then the definition
of $U$ gives
\[
U(x,z)=f^{(-1)}(f(x)+f(z)) \quad\text{and}\quad
U(y,z)=f^{(-1)}(f(y)+f(z)).
\]
Consequently,
\[
\begin{aligned}
f^{(-1)}(f(x)+f(z)) &=U(x,z)\le U(y,z)\\
&=f^{(-1)}(f(y)+f(z)).
\end{aligned}
\]
This establishes conditions \textup{(A1)} and \textup{(A2)}.

For condition \textup{(A3)}, suppose that $f(x)<0\le f(y)$ and $f(z)>0$. By the
definition of $U$,
\[
U(x,z)=f^{-1}(\min\{f(x),f(z)\})=x \quad\text{and}\quad
U(y,z)=f^{(-1)}(f(y)+f(z)).
\]
The monotonicity of $U$ therefore implies
\[
x=U(x,z)\le U(y,z)=f^{(-1)}(f(y)+f(z)).
\]

For condition \textup{(A4)}, assume that $f(x)\le 0<f(y)$ and $f(z)<0$. Then
\[
U(x,z)=f^{(-1)}(f(x)+f(z)) \quad\text{and}\quad
U(y,z)=f^{-1}(\min\{f(y),f(z)\})=z.
\]
It follows that
\[
f^{(-1)}(f(x)+f(z))=U(x,z)\le U(y,z)=z.
\]
This completes the proof.
\end{proof}

The sufficient conditions in Theorem~\ref{Th2.8} imply
conditions \textup{(A1)}--\textup{(A4)} of
Theorem~\ref{Th3.1}. Indeed, under the conditions of
Theorem~\ref{Th2.8}, the operation $U$ is a uninorm and
condition \textup{(H1)} holds. The implication therefore
follows from the necessity in Theorem~\ref{Th3.1}.
The following example shows that the converse does not hold.

\begin{example}\label{Ex3.2}
Let $L=\{0_L,e,a,b,c,d,1_L\}$ be the bounded lattice whose Hasse diagram is
shown in Figure~\ref{Fig3.2}. The incomparable pairs are $a\parallel b$, $b\parallel c$, and
$c\parallel d$.

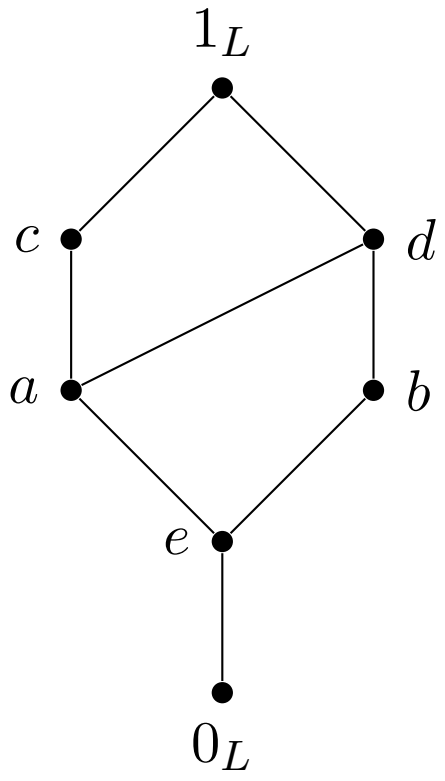
\begin{figure}[H]
\centering
\begin{tikzpicture}[
    vertex/.style={circle, fill=black, inner sep=0pt, minimum size=4pt}
]
    \node[vertex, label=above:$1_L$] (top)    at ( 0.0,4) {};
    \node[vertex, label=left:$c$]    (c)      at (-1.0,3) {};
    \node[vertex, label=right:$d$]   (d)      at ( 1.0,3) {};
    \node[vertex, label=left:$a$]    (a)      at (-1.0,2) {};
    \node[vertex, label=right:$b$]   (b)      at ( 1.0,2) {};
    \node[vertex, label=left:$e$]    (e)      at ( 0.0,1) {};
    \node[vertex, label=below:$0_L$] (bottom) at ( 0.0,0) {};

    \draw (top) -- (c) -- (a) -- (e) -- (bottom);
    \draw (top) -- (d) -- (b) -- (e);
    \draw (a) -- (d);
\end{tikzpicture}
\caption{The bounded lattice $L$ in Example~\ref{Ex3.2}.}
\label{Fig3.2}
\end{figure}

Define $f:L\to[-\infty,+\infty]$ by the values in Table~\ref{tab:f-values}.

\begin{table}[htbp]
\centering
\caption{The values of $f$ on $L$ in Example~\ref{Ex3.2}.}
\label{tab:f-values}
\begin{tabular}{c|ccccccc}
$x$    & $0_L$ & $e$ & $a$ & $b$ & $c$ & $d$ & $1_L$ \\ \hline
$f(x)$ & $-1$  & $0$ & $3$ & $5$ & $6$ & $8$ & $9$
\end{tabular}
\end{table}
Then $f$ is injective and increasing, and $f(e)=0$. Since $L$ is a
finite lattice, it is a complete lattice. Thus the pseudo-inverse of $f$
exists on $[-\infty,+\infty]$ and is given by

\begin{equation}\label{eq:pseudo-inverse-example}
f^{(-1)}(t)=
\begin{cases}
0_L, & t\in[-\infty,-1],\\
e,   & t\in(-1,3),\\
a,   & t=3,\\
e,   & t\in(3,5),\\
b,   & t=5,\\
a,   & t\in(5,6),\\
c,   & t=6,\\
d,   & t\in(6,8],\\
1_L, & t\in(8,+\infty].
\end{cases}
\end{equation}
In particular, $3<5$ but $f^{(-1)}(3)=a\parallel b=f^{(-1)}(5)$,
illustrating that the pseudo-inverse need not be increasing on a lattice that is not a chain.

We first check condition \textup{(H1)}. Among
the sums of two strictly positive values of $f$, those not exceeding
$f(1_L)=9$ are
\[
3+3=6,\qquad 3+5=8,\qquad 3+6=9,
\]
all of which belong to $\Ran(f)$. The sums of two nonpositive values belong
to $\{-2,-1,0\}$, where $-2<f(0_L)$ and $-1,0\in\Ran(f)$. Moreover,
$f(x)+f(e)=f(x)\in\Ran(f)$ for every $x\in L$. Consequently, 
condition \textup{(H1)} holds.

The operation $U$ defined in Theorem~\ref{Th3.1} is given
in Table~\ref{tab:operation-U}.

\begin{table}[htbp]
\centering
\caption{The values of the operation $U$ in Example~\ref{Ex3.2}.}
\label{tab:operation-U}
\begin{tabular}{c|ccccccc}
$U$   & $0_L$ & $e$ & $a$ & $b$ & $c$ & $d$ & $1_L$ \\ \hline
$0_L$ & $0_L$ & $0_L$ & $0_L$ & $0_L$ & $0_L$ & $0_L$ & $0_L$ \\
$e$   & $0_L$ & $e$   & $a$   & $b$   & $c$   & $d$   & $1_L$ \\
$a$   & $0_L$ & $a$   & $c$   & $d$   & $1_L$ & $1_L$ & $1_L$ \\
$b$   & $0_L$ & $b$   & $d$   & $1_L$ & $1_L$ & $1_L$ & $1_L$ \\
$c$   & $0_L$ & $c$   & $1_L$ & $1_L$ & $1_L$ & $1_L$ & $1_L$ \\
$d$   & $0_L$ & $d$   & $1_L$ & $1_L$ & $1_L$ & $1_L$ & $1_L$ \\
$1_L$ & $0_L$ & $1_L$ & $1_L$ & $1_L$ & $1_L$ & $1_L$ & $1_L$
\end{tabular}
\end{table}

We now check conditions \textup{(A1)}--\textup{(A4)} of Theorem~\ref{Th3.1}.
Let $x,y,z\in L$ with $x\le y$.

For condition \textup{(A1)}, suppose that $f(x),f(y),f(z)\le 0$. Then
$x,y,z\in\{0_L,e\}$. If $z=e$, then
\[
f^{(-1)}(f(x)+f(z))=x\le y=f^{(-1)}(f(y)+f(z)).
\]
If $z=0_L$, then
\[
f^{(-1)}(f(x)+f(z))=0_L=f^{(-1)}(f(y)+f(z)).
\]
Thus, condition \textup{(A1)} holds.

For condition \textup{(A2)}, suppose that $f(x),f(y),f(z)\ge 0$. Then
$x,y,z\in[e,1_L]$. By Figure~\ref{Fig3.2} and Table~\ref{tab:operation-U}, we
have $U(x,z)\le U(y,z)$ whenever $x\le y$; since $x,y,z$ range over the
interval $[e,1_L]$, it suffices to check the covering relations of that
interval. Hence,
\[
f^{(-1)}(f(x)+f(z))=U(x,z)\le U(y,z)=f^{(-1)}(f(y)+f(z)).
\]
Therefore, condition \textup{(A2)} holds.

For condition \textup{(A3)}, suppose that $f(x)<0\le f(y)$ and $f(z)>0$. Since
$0_L$ is the only element of $L$ with a negative image under $f$, we have
$x=0_L$. Consequently,
\[
x=0_L\le f^{(-1)}(f(y)+f(z)).
\]
Thus, condition \textup{(A3)} holds.

For condition \textup{(A4)}, suppose that $f(x)\le 0<f(y)$ and $f(z)<0$. Then
$z=0_L$ and $x\in\{0_L,e\}$. In either case,
\[
f^{(-1)}(f(x)+f(z))=0_L=z.
\]
Hence, condition \textup{(A4)} holds.

By Theorem~\ref{Th3.1}, $U$ is a uninorm on $L$ with neutral element $e$. Condition \textup{(H3)} also holds, since $0_L$ is the only element with
a negative generator value.
However, condition \textup{(H2)} in Theorem~\ref{Th2.8} is not satisfied.
Indeed,
\[
f(c)=6=f(a)+f(a),\qquad f(d)=8=f(a)+f(b).
\]
Thus $f(a)=3$ is a common summand of $f(c)$ and $f(d)$, but $c\parallel d$.
Hence, condition \textup{(H2)} fails.
\end{example}

\begin{remark}\label{rem:Ex3.2}
Example~\ref{Ex3.2} also shows that condition \textup{(H2)} in
Theorem~\ref{Th2.8} is not necessary for the operation in \eqref{eq:2.2} to be
a uninorm, even when conditions \textup{(H1)} and \textup{(H3)} are satisfied. 

Moreover, the
uninorm $U$ in Example~\ref{Ex3.2} cannot be obtained from
Theorem~\ref{Th2.8} by any choice of the generator. More precisely, there is
no injective increasing function $g:L\to[-\infty,+\infty]$ with $g(e)=0$
that satisfies both \textup{(H1)} and \textup{(H2)} and represents $U$
through \eqref{eq:2.2}, with $f$ replaced by $g$.
Suppose that such a function $g$ exists. Since $e<a$ and $e<b$, the
injectivity and monotonicity of $g$ imply that
\[
g(a)>0
\qquad\text{and}\qquad
g(b)>0.
\]
By condition \textup{(H1)} applied to $g$,
\[
g(a)+g(a),\;g(a)+g(b)
\in\Ran(g)\cup(g(1_L),+\infty].
\]
If either sum belongs to $(g(1_L),+\infty]$, its pseudo-inverse under $g$ is
$1_L$. However, the operation table in Example~\ref{Ex3.2} gives
\[
U(a,a)=c\ne1_L,
\qquad
U(a,b)=d\ne1_L.
\]
Therefore, both sums belong to $\Ran(g)$, and the definition of $U$ yields
\[
g(c)=g(a)+g(a),
\qquad
g(d)=g(a)+g(b).
\]
Thus, $g(a)$ is a common summand of $g(c)$ and $g(d)$. Condition
\textup{(H2)} applied to $g$ then implies that $c$ and $d$ are comparable,
contradicting $c\parallel d$.

Consequently, on the lattice in Example~\ref{Ex3.2}, the class of
uninorms covered by Theorem~\ref{Th3.1} properly contains the class
obtained under the sufficient conditions of Theorem~\ref{Th2.8}.
\end{remark}

\section{A characterization without the restriction on sums of generator values}

In the previous section, we studied the operation defined by
\eqref{eq:2.2} under condition \textup{(H1)}. In this section, we
establish necessary and sufficient conditions for this operation to be a
uninorm without assuming condition \textup{(H1)}. An example shows that it can be a
uninorm even when condition \textup{(H1)} is not satisfied.

Throughout this section, let $L$ be a bounded lattice,
$e\in L\setminus\{0_L,1_L\}$, and $f:L\to[-\infty,+\infty]$ be an injective
increasing function such that $f(e)=0$ and the pseudo-inverse $f^{(-1)}$
exists on $[-\infty,+\infty]$, unless otherwise stated. In particular, this existence assumption holds automatically on every
finite lattice and, more generally, every complete lattice.

 Recall that $f^{(-1)}$ is given by \eqref{eq:2.1}.
Define a function $G:[-\infty,+\infty]\to\Ran(f)$ by
\begin{equation}\label{eq:4.1}
G(t)=f\bigl(f^{(-1)}(t)\bigr),\qquad t\in[-\infty,+\infty].
\end{equation}
By the definitions of $G$ and $f^{(-1)}$, we have
\[
f^{(-1)}(G(t))=f^{(-1)}(t)
\qquad\text{for all }t\in[-\infty,+\infty].
\]
Define a binary operator $\odot$ on $\Ran(f)$ as follows:
for any $x,y\in L$,
\begin{equation}\label{eq:4.2}
f(x)\odot f(y)=
\begin{cases}
G\bigl(f(x)+f(y)\bigr),
& f(x),f(y)\ge 0 \text{ or } f(x),f(y)\le 0,\\[2mm]
\min\{f(x),f(y)\},
& f(x)<0<f(y) \text{ or } f(y)<0<f(x).
\end{cases}
\end{equation}

 Let $U:L^2\to L$ be the operation defined by \eqref{eq:2.2}. Although
condition \textup{(H1)} is not assumed in this section, $U$ is well-defined
because $f^{(-1)}$ exists on $[-\infty,+\infty]$.

\begin{lemma}\label{Lem4.1}
For any $x,y\in L$, if $f(x)<0$ and $f(y)<0$, then
\[
G(f(x)+f(y))<0.
\]
\end{lemma}

\begin{proof}
Let $x,y\in L$. 
If $f(x)+f(y)\in\Ran(f)$, by the definition of $G$,
\[
G(f(x)+f(y))=f(x)+f(y)<0.
\]

Now suppose that $f(x)+f(y)\notin\Ran(f)$. Since $f(y)<0$, we have
$f(x)+f(y)\le f(x)$. If $f(x)+f(y)=f(x)$, then $f(x)+f(y)\in\Ran(f)$. This contradicts our
assumption that $f(x)+f(y)\notin\Ran(f)$. Hence
$f(x)+f(y)<f(x)$. It follows that
\[
x\in\{u\in L:f(u)>f(x)+f(y)\}.
\]
The assumption that the pseudo-inverse $f^{(-1)}$ exists gives
\[
f^{(-1)}(f(x)+f(y))
=\inf\{u\in L:f(u)>f(x)+f(y)\}\le x.
\]
Since $f$ is increasing, we conclude that
\[
G(f(x)+f(y))
=f\bigl(f^{(-1)}(f(x)+f(y))\bigr)\le f(x)<0.
\]
Thus $G(f(x)+f(y))<0$.
\end{proof}

\begin{lemma}\label{Lem4.2}
For any $x,y\in L$, $f(U(x,y))=f(x)\odot f(y)$.
\end{lemma}

\begin{proof}
If $f(x),f(y)\ge 0$ or $f(x),f(y)\le 0$, then
\[
f(U(x,y))
=f\bigl(f^{(-1)}(f(x)+f(y))\bigr)
=G(f(x)+f(y))
=f(x)\odot f(y).
\]
If $f(x)<0<f(y)$ or $f(y)<0<f(x)$, then
\[
f(U(x,y))=f\bigl(f^{-1}(\min\{f(x),f(y)\})\bigr)
=\min\{f(x),f(y)\}=f(x)\odot f(y).
\]
Thus, $f(U(x,y))=f(x)\odot f(y)$ for $x,y\in L$.
\end{proof}

\begin{lemma}\label{Lem4.3}
The operation $U$ defined by \eqref{eq:2.2} is associative if and only if
$\odot$ is associative on $\Ran(f)$.
\end{lemma}

\begin{proof}
By Lemma~\ref{Lem4.2}, for all $x,y,z\in L$,
\[
\begin{aligned}
f(U(U(x,y),z))&=(f(x)\odot f(y))\odot f(z),\\
f(U(x,U(y,z)))&=f(x)\odot(f(y)\odot f(z)).
\end{aligned}
\]
Since $f$ is injective and maps $L$ onto $\Ran(f)$, the
associativity of $U$ is equivalent to the associativity of $\odot$
on $\Ran(f)$.
\end{proof}

\begin{theorem}\label{Th4.4}
The operation $U$ defined by \eqref{eq:2.2} is a uninorm on $L$ with neutral
element $e$ if and only if conditions \textup{(A1)}--\textup{(A4)} stated in
Theorem~\ref{Th3.1} hold, together with the following conditions for all
$x,y,z\in L$:
\begin{enumerate}
  \item[\textup{\textbf{(A5)}}] if $f(x),f(y),f(z)<0$, then
  $G(G(f(x)+f(y))+f(z))=G(f(x)+G(f(y)+f(z)))$;

  \item[\textup{\textbf{(A6)}}] if $f(x),f(y),f(z)>0$, then
  $G(f(x)+f(y))\odot f(z)=f(x)\odot G(f(y)+f(z))$.
\end{enumerate}

\end{theorem}

\begin{proof}
\noindent$\boldsymbol{(\Rightarrow)}$
Suppose that $U$ is a uninorm on $L$ with neutral element $e$. We first show that conditions \textup{(A1)}--\textup{(A4)} hold.
For any $x,y,z\in L$ with $x\le y$, the monotonicity of $U$ yields
$U(x,z)\le U(y,z)$.

 If $f(x),f(y),f(z)\le 0$ or $f(x),f(y),f(z)\ge 0$, then the definition of $U$ gives
\[
f^{(-1)}(f(x)+f(z))=U(x,z)\le U(y,z)
=f^{(-1)}(f(y)+f(z)).
\]
This establishes conditions \textup{(A1)} and \textup{(A2)}.

For condition \textup{(A3)}, assume that $f(x)<0\le f(y)$ and $f(z)>0$. Then\[
U(x,z)=f^{-1}(\min\{f(x),f(z)\})=x \quad\text{and}\quad
U(y,z)=f^{(-1)}(f(y)+f(z)).
\]
It follows that
\[
x=U(x,z)\le U(y,z)=f^{(-1)}(f(y)+f(z)).
\]

For condition \textup{(A4)}, suppose that $f(x)\le 0<f(y)$ and $f(z)<0$. By the definition of $U$, \[
U(x,z)=f^{(-1)}(f(x)+f(z)) \quad\text{and}\quad
U(y,z)=f^{-1}(\min\{f(y),f(z)\})=z.
\]
The monotonicity of $U$ therefore implies
\[
f^{(-1)}(f(x)+f(z))=U(x,z)\le U(y,z)=z.
\]

We next show that conditions \textup{(A5)} and \textup{(A6)} hold. Let $x,y,z\in L$ be arbitrary.

For condition \textup{(A5)}, assume that $f(x),f(y),f(z)<0$. By
Lemma~\ref{Lem4.1}, $G(f(x)+f(y))<0$ and $G(f(y)+f(z))<0$. Hence the
associativity of $U$ gives
\[
\begin{aligned}
G(G(f(x)+f(y))+f(z))
&=f(U(U(x,y),z))\\
&=f(U(x,U(y,z)))\\
&=G(f(x)+G(f(y)+f(z))).
\end{aligned}
\]

For condition \textup{(A6)}, assume that $f(x),f(y),f(z)>0$.
Again by associativity,
\[
\begin{aligned}
G(f(x)+f(y))\odot f(z)
&=f(U(U(x,y),z))\\
&=f(U(x,U(y,z)))\\
&=f(x)\odot G(f(y)+f(z)).
\end{aligned}
\]

$\boldsymbol{(\Leftarrow)}$ Assume that conditions \textup{(A1)}--\textup{(A6)} hold.
We show that $U$ is commutative, associative, and increasing in each
variable, and that $e$ is its neutral element.

\noindent\textbf{(1) Commutativity and neutral element.}

The definition of $U$ is symmetric in $x$ and $y$, so $U$ is commutative.
Since $f(e)=0$, for every $x\in L$ we have
\[
U(x,e)=f^{(-1)}(f(x)+f(e))=f^{(-1)}(f(x))=x.
\]
This means that $e$ is a neutral element of $U$.

\noindent\textbf{(2) Monotonicity.}

Let $x,y,z\in L$ with $x\le y$. Since $f$ is increasing, $f(x)\le f(y)$. We
prove $U(x,z)\le U(y,z)$ by considering first the sign of $f(z)$, and then
the signs of $f(x),f(y)$.

\case{1.} $f(z)=0$.

Since $f$ is injective and $f(e)=0$, we have $z=e$. Thus
\[
U(x,z)=x\le y=U(y,z).
\]

\case{2.} $f(z)>0$.
\begin{itemize}
  \item If $f(x)\le f(y)<0$, then $f(x),f(y)<0<f(z)$. Hence, by the definition
  of $U$,
  \[
  \begin{aligned}
  U(x,z)&=f^{-1}(\min\{f(x),f(z)\})=f^{-1}(f(x))=x\\
  &\le y=f^{-1}(f(y))=f^{-1}(\min\{f(y),f(z)\})=U(y,z).
  \end{aligned}
  \]
  \item If $f(x)<0\le f(y)$, then
  \[
  U(x,z)=f^{-1}(\min\{f(x),f(z)\})=f^{-1}(f(x))=x,
  \]
  while $U(y,z)=f^{(-1)}(f(y)+f(z))$. It follows from condition \textup{(A3)} that
  \[
  U(x,z)=x\le f^{(-1)}(f(y)+f(z))=U(y,z).
  \]
  \item If $0\le f(x)\le f(y)$, then, since $f(z)>0$, we have
  $f(x),f(y),f(z)\ge 0$. By the definition of $U$ and condition \textup{(A2)},
  \[
  \begin{aligned}
  U(x,z)
  &=f^{(-1)}(f(x)+f(z))\le f^{(-1)}(f(y)+f(z))=U(y,z).
  \end{aligned}
  \]
\end{itemize}

\case{3.} $f(z)<0$.
\begin{itemize}
  \item If $f(x)\le f(y)\le 0$, then $f(x),f(y),f(z)\le 0$, and condition \textup{(A1)}
  gives
  \[
  U(x,z)=f^{(-1)}(f(x)+f(z))
  \le f^{(-1)}(f(y)+f(z))=U(y,z).
  \]
  \item If $f(x)\le 0<f(y)$, then condition \textup{(A4)} implies
  \[
  U(x,z)=f^{(-1)}(f(x)+f(z))\le z=U(y,z).
  \]
  \item If $0<f(x)\le f(y)$, then $f(z)<0<f(x)\le f(y)$, hence
  \[
  \begin{aligned}
  U(x,z)&=f^{-1}(\min\{f(x),f(z)\})=z\\
  &=f^{-1}(\min\{f(y),f(z)\})=U(y,z).
  \end{aligned}
  \]
\end{itemize}

We have shown that $U(x,z)\le U(y,z)$ whenever $x\le y$. Moreover, the
commutativity of $U$ gives
\[
U(z,x)=U(x,z)\le U(y,z)=U(z,y).
\]
Thus $U$ is increasing in each variable.

\needspace{5\baselineskip}
\noindent\textbf{(3) Associativity.}

We prove $U(U(x,y),z)=U(x,U(y,z))$ for all $x,y,z\in L$.
By Lemma~\ref{Lem4.2},
\[
\begin{aligned}
f(U(U(x,y),z))
&=(f(x)\odot f(y))\odot f(z),\\
f(U(x,U(y,z)))
&=f(x)\odot(f(y)\odot f(z)).
\end{aligned}
\]
Since $f$ is injective, it suffices to prove that
\[
(f(x)\odot f(y))\odot f(z)
=
f(x)\odot(f(y)\odot f(z)).
\]

We first show that
\[
G(f(y)+f(z))\ge 0
\qquad\text{whenever } f(y),f(z)>0.
\]
Since $e<1_L$, the injectivity and monotonicity of $f$ give $f(1_L)>0$.
Thus $f(z)+f(1_L)\ge f(1_L)$. If $f(z)+f(1_L)=f(1_L)$, then
\[
f^{(-1)}(f(z)+f(1_L))=f^{-1}(f(1_L))=1_L.
\]
If $f(z)+f(1_L)>f(1_L)$, then the set
\[
\{u\in L:f(u)>f(z)+f(1_L)\}
\]
is empty, and hence
\[
f^{(-1)}(f(z)+f(1_L))=\inf\varnothing=1_L.
\]
Therefore, $G(f(z)+f(1_L))=f(1_L)$. Similarly, $G(f(y)+f(1_L))=f(1_L)$. Since
$f(y),f(1_L)>0$, it follows from \eqref{eq:4.2} that
\[
f(y)\odot f(1_L)=G(f(y)+f(1_L))=f(1_L).
\]

Applying condition \textup{(A6)} to $(y,z,1_L)$, we obtain
\[
\begin{aligned}
G(f(y)+f(z))\odot f(1_L)
&=f(y)\odot G(f(z)+f(1_L))\\
&=f(y)\odot f(1_L)=f(1_L)>0.
\end{aligned}
\]
If $G(f(y)+f(z))<0$, then, by \eqref{eq:4.2},
\[
G(f(y)+f(z))\odot f(1_L)=G(f(y)+f(z))<0,
\]
which is a contradiction. Therefore $G(f(y)+f(z))\ge 0$.

Note that $e$ is a neutral element of $U$. Lemma~\ref{Lem4.2} shows that
$0=f(e)$ is a neutral element of $\odot$. Note also that $\odot$ is
commutative by \eqref{eq:4.2}. Hence the associativity identity
holds if at least one of $x,y,z$ equals $e$. We may therefore assume that
$x,y,z\ne e$. Since $f$ is injective and $f(e)=0$, the values $f(x)$, $f(y)$,
and $f(z)$ are all nonzero. We consider the eight possible combinations of
their signs.

\case{1.} $f(x)<0$, $f(y)<0$, $f(z)<0$.

By Lemma~\ref{Lem4.1}, we have
$G(f(x)+f(y))<0$ and $G(f(y)+f(z))<0$. Hence, condition \textup{(A5)} gives
\[
\begin{aligned}
(f(x)\odot f(y))\odot f(z)
&=G(G(f(x)+f(y))+f(z))\\
&=G(f(x)+G(f(y)+f(z)))\\
&=f(x)\odot(f(y)\odot f(z)).
\end{aligned}
\]

\case{2.} $f(x)>0$, $f(y)>0$, $f(z)>0$.

It follows from condition \textup{(A6)} that
\[
\begin{aligned}
(f(x)\odot f(y))\odot f(z)
&=G(f(x)+f(y))\odot f(z)\\
&=f(x)\odot G(f(y)+f(z))\\
&=f(x)\odot(f(y)\odot f(z)).
\end{aligned}
\]

\case{3.} $f(x)<0$, $f(y)>0$, $f(z)>0$.

By the definition of $\odot$,
\[
\begin{aligned}
(f(x)\odot f(y))\odot f(z)
&=\min\{f(x),f(y)\}\odot f(z)\\
&=f(x)\odot f(z)=\min\{f(x),f(z)\}=f(x).
\end{aligned}
\]
We have already proved $G(f(y)+f(z))\ge 0$.
\begin{itemize}
  \item If $G(f(y)+f(z))>0$, then
  \[
  f(x)\odot(f(y)\odot f(z))
  =\min\{f(x),G(f(y)+f(z))\}=f(x).
  \]
  \item If $G(f(y)+f(z))=0$, then
  \[
  f(x)\odot(f(y)\odot f(z))=f(x)\odot 0=G(f(x))=f(x).
  \]
\end{itemize}
Thus $f(x)\odot(f(y)\odot f(z))=(f(x)\odot f(y))\odot f(z)$.

\case{4.} $f(x)>0$, $f(y)>0$, $f(z)<0$.

By the commutativity of $\odot$, this case follows from Case 3 applied to the
triple $(z,y,x)$.

\case{5.} $f(x)>0$, $f(y)<0$, $f(z)>0$.

By the definition of the binary operation $\odot$, we have
\[
(f(x)\odot f(y))\odot f(z)=f(y)\odot f(z)=f(y)=f(x)\odot f(y)=f(x)\odot(f(y)\odot f(z)).
\]

\case{6.} $f(x)<0$, $f(y)<0$, $f(z)>0$.

By Lemma~\ref{Lem4.1}, $G(f(x)+f(y))<0$. Hence,
\[
\begin{aligned}
(f(x)\odot f(y))\odot f(z)
&=G(f(x)+f(y))\odot f(z)\\
&=\min\{G(f(x)+f(y)),f(z)\}\\
&=G(f(x)+f(y))=f(x)\odot f(y),
\end{aligned}
\]
and
\[
f(x)\odot(f(y)\odot f(z))
=f(x)\odot\min\{f(y),f(z)\}=f(x)\odot f(y).
\]
Therefore, $
(f(x)\odot f(y))\odot f(z)=f(x)\odot(f(y)\odot f(z)).$

\case{7.} $f(x)>0$, $f(y)<0$, $f(z)<0$.

By the commutativity of $\odot$, this case follows from Case 6 applied to the
triple $(z,y,x)$.

\needspace{6\baselineskip}
\case{8.} $f(x)<0$, $f(y)>0$, $f(z)<0$.

By the definition of $\odot$, we have
\[
\begin{aligned}
(f(x)\odot f(y))\odot f(z)
&=f(x)\odot f(z)\\
&=f(x)\odot(f(y)\odot f(z)).
\end{aligned}
\]

Thus, $\odot$ is associative, and so is $U$.
Together with the preceding results, this shows that $U$ is
a uninorm on $L$ with neutral element $e$.
\end{proof}

Under the standing assumptions of this section, conditions
\textup{(A1)}--\textup{(A4)} characterize the monotonicity
of $U$, while \textup{(A5)} and \textup{(A6)} address
associativity when the generator values are all negative
or all positive, respectively.

In particular, condition \textup{(A3)} implies condition
\textup{(H3)} of Theorem~\ref{Th2.8}. For $x,y\in L$ with
$f(x)<0<f(y)$ and $x<e$, applying \textup{(A3)} to $(x,e,y)$ yields
\[
x\le f^{(-1)}(f(e)+f(y))=y.
\]
Since $f(x)<f(y)$, we have $x\ne y$, and hence $x<y$.
Thus, condition \textup{(H3)} is
necessary even without assuming \textup{(H1)}.

\begin{example}\label{Ex4.5}
Let $L=\{0_L,a,b,e,c,1_L\}$ be the bounded lattice whose Hasse diagram is
shown in Figure~\ref{Fig4.5}. The only incomparable pair is $a\parallel b$.
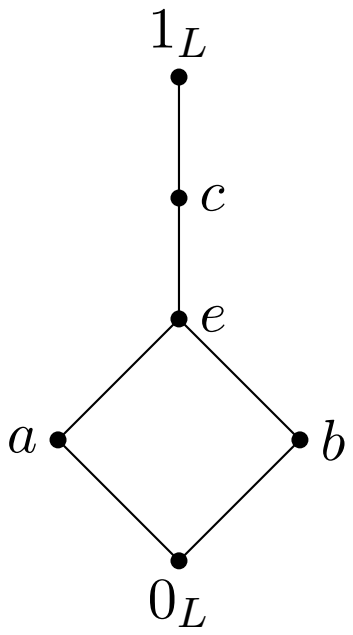
\begin{figure}[H]
\centering
\begin{tikzpicture}[x=0.8cm, y=0.8cm]
    \coordinate (top)    at (0,4);
    \coordinate (c)      at (0,3);
    \coordinate (e)      at (0,2);
    \coordinate (a)      at (-1,1);
    \coordinate (b)      at (1,1);
    \coordinate (bottom) at (0,0);

    \draw (top) -- (c) -- (e);
    \draw (e) -- (a) -- (bottom) -- (b) -- (e);

    \foreach \v in {top,c,e,a,b,bottom}
        \fill (\v) circle[radius=1.6pt];

    \node[above] at (top)    {$1_L$};
    \node[right] at (c)      {$c$};
    \node[right] at (e)      {$e$};
    \node[left]  at (a)      {$a$};
    \node[right] at (b)      {$b$};
    \node[below] at (bottom) {$0_L$};
\end{tikzpicture}
\caption{The bounded lattice $L$ in Example~\ref{Ex4.5}.}
\label{Fig4.5}
\end{figure}

Define $f:L\to[-\infty,+\infty]$ by the values in Table~\ref{tab:f-values-second}.
\begin{table}[H]
\centering
\caption{The values of $f$ on $L$ in Example~\ref{Ex4.5}.}
\label{tab:f-values-second}
\begin{tabular}{c|cccccc}
$x$    & $0_L$ & $a$  & $b$  & $e$ & $c$ & $1_L$ \\ \hline
$f(x)$ & $-6$  & $-4$ & $-3$ & $0$ & $1$ & $3$
\end{tabular}
\end{table}
Then $f$ is injective and increasing, and $f(e)=0$. Since $L$ is a finite
lattice, the pseudo-inverse $f^{(-1)}:[-\infty,+\infty]\to L$ exists and is given by
\begin{equation}\label{eq:pseudo-inverse-second}
f^{(-1)}(t)=
\begin{cases}
0_L, & t\in[-\infty,-4),\\
a,   & t=-4,\\
b,   & t\in(-4,-3],\\
e,   & t\in(-3,0],\\
c,   & t\in(0,1],\\
1_L, & t\in(1,+\infty].
\end{cases}
\end{equation}

If $f(x),f(y)<0$, then $f(x)+f(y)\le -6=f(0_L)$. Hence, by the definition of the
pseudo-inverse, we have $U(x,y)=0_L$.

If $f(x),f(y)>0$, then $x,y\in\{c,1_L\}$. In particular,
$f(c)+f(c)=2\notin\Ran(f)$. Since $f(0_L)<2<f(1_L)$ and $2\notin\Ran(f)$,
condition \textup{(H1)} is not satisfied. By the
definition of the pseudo-inverse,
\[
U(c,c)=f^{(-1)}(2)=\inf\{u\in L:f(u)>2\}=\inf\{1_L\}=1_L.
\]
The remaining positive sums are $4$ and $6$. Both are greater than
$f(1_L)=3$, so by the definition of the pseudo-inverse,
$f^{(-1)}(4)=f^{(-1)}(6)=1_L$. Together with $f^{(-1)}(2)=1_L$, this gives
$U(x,y)=1_L$ whenever $f(x),f(y)>0$.

If $f(x)<0<f(y)$, then $U(x,y)=x$. If $f(y)<0<f(x)$, then $U(x,y)=y$.
Since $f(e)=0$, we also have $U(x,e)=U(e,x)=x$ ($x\in L$). Consequently, the
operation table of $U$ is given in Table~\ref{tab:operation-U-second}.
\begin{table}[H]
\centering
\caption{The values of the operation $U$ in Example~\ref{Ex4.5}.}
\label{tab:operation-U-second}
\begin{tabular}{c|cccccc}
$U$   & $0_L$ & $a$   & $b$   & $e$   & $c$   & $1_L$ \\ \hline
$0_L$ & $0_L$ & $0_L$ & $0_L$ & $0_L$ & $0_L$ & $0_L$ \\
$a$   & $0_L$ & $0_L$ & $0_L$ & $a$   & $a$   & $a$ \\
$b$   & $0_L$ & $0_L$ & $0_L$ & $b$   & $b$   & $b$ \\
$e$   & $0_L$ & $a$   & $b$   & $e$   & $c$   & $1_L$ \\
$c$   & $0_L$ & $a$   & $b$   & $c$   & $1_L$ & $1_L$ \\
$1_L$ & $0_L$ & $a$   & $b$   & $1_L$ & $1_L$ & $1_L$
\end{tabular}
\end{table}

\needspace{13\baselineskip}
We now check conditions \textup{(A1)}--\textup{(A6)} of Theorem~\ref{Th4.4}.

For condition \textup{(A1)}, suppose that $x\le y$ and $f(x),f(y),f(z)\le 0$.
If $z=e$, then $U(x,z)=x\leq y=U(y,z)$. If $z<e$, then
\[
\begin{aligned}
U(x,z)&=0_L=U(y,z),      &\quad &y<e,\\
U(x,z)&=0_L\leq z=U(y,z),&\quad &x<e=y,\\
U(x,z)&=z=U(y,z),        &\quad &x=y=e.
\end{aligned}
\]
Thus, $U(x,z)\le U(y,z)$, that is,
$f^{(-1)}(f(x)+f(z))\le f^{(-1)}(f(y)+f(z))$, which is precisely
condition \textup{(A1)}.
Conditions \textup{(A2)}--\textup{(A4)} follow by the same case analysis.

For condition \textup{(A5)}, suppose that $f(x),f(y),f(z)<0$.
The pseudo-inverse of the sum of any two negative values is $0_L$.
Hence,
\[
G(f(x)+f(y))
=
G(f(y)+f(z))
=
f(0_L)
=
-6.
\]
Since $-6+f(z)\le -6$ and $f(x)-6\le -6$, we obtain
\[
\begin{aligned}
G(G(f(x)+f(y))+f(z))
&=G(-6+f(z))=-6,\\
G(f(x)+G(f(y)+f(z)))
&=G(f(x)-6)=-6.
\end{aligned}
\]
Thus, condition \textup{(A5)} holds.

For condition \textup{(A6)}, suppose that $f(x),f(y),f(z)>0$.
The pseudo-inverse of the sum of any two positive values is $1_L$.
Hence,
\[
G(f(x)+f(y))
=
G(f(y)+f(z))
=
f(1_L)
=
3.
\]
Since $f(x),f(z)>0$, it follows that
\[
\begin{aligned}
G(f(x)+f(y))\odot f(z)
&=G(3+f(z))=3,\\
f(x)\odot G(f(y)+f(z))
&=G(f(x)+3)=3.
\end{aligned}
\]
Thus, condition \textup{(A6)} holds.

Consequently, $U$ is a uninorm on $L$ with neutral element $e$, although $f$
does not satisfy condition \textup{(H1)}.

\end{example}

\begin{remark}
Example~\ref{Ex4.5} shows that condition \textup{(H1)} is not
necessary for the construction to yield a uninorm from a given
generator. Nevertheless, the uninorm obtained in this example
can also be obtained by the same construction from a generator
satisfying \textup{(H1)}. In fact, it suffices to replace
$f(1_L)=3$ by $2$ and leave all other values of $f$ unchanged.

Thus, Example~\ref{Ex4.5} does not by itself show that removing
\textup{(H1)} enlarges the class of uninorms obtained by the
construction. Example~\ref{ex:chain-strict} below shows that such
an enlargement does occur on a finite chain.
\end{remark}

\begin{theorem}\label{in4.6}
Under the standing assumptions of this section, suppose further that $L$ is a bounded
chain. The operation $U$ defined by \eqref{eq:2.2} is a uninorm on $L$
with neutral element $e$ if and only if the identity
\begin{equation}\label{eq:in4.6}
G(G(f(x)+f(y))+f(z))=G(f(x)+G(f(y)+f(z)))
\end{equation}
holds for all $x,y,z\in L$ such that
$f(x),f(y),f(z)\ge 0$ or $f(x),f(y),f(z)\le 0$.
\end{theorem}

\begin{proof}
Since $L$ is a chain and $f$ is injective and increasing, the
pseudo-inverse in \eqref{eq:2.1} can be written as
\[
f^{(-1)}(t)=\inf\{u\in L:f(u)\ge t\}
\qquad\text{for all }t\in[-\infty,+\infty].
\]
To see this, first suppose that $t\in\Ran(f)$. Then $f^{-1}(t)$ is
the least element of $\{u\in L:f(u)\ge t\}$. If $t\notin\Ran(f)$,
the conditions $f(u)\ge t$ and $f(u)>t$ are equivalent.

Moreover, for $s\le t$, we have
\[
\{u\in L:f(u)\ge t\}\subseteq\{u\in L:f(u)\ge s\}.
\]
Hence $f^{(-1)}$ is increasing, and so is $G=f\circ f^{(-1)}$.
By the definition of $f^{(-1)}$, we also have $G(f(x))=f(x)$ for
every $x\in L$.

Since $G$ is increasing and $G(0)=0$, it maps nonnegative values to
nonnegative values and nonpositive values to nonpositive values.
Therefore, whenever $f(x),f(y),f(z)$ are all nonnegative or all
nonpositive, the definition of $\odot$ yields
\[
\begin{aligned}
	(f(x)\odot f(y))\odot f(z)
	&=G\bigl(G(f(x)+f(y))+f(z)\bigr),\\
	f(x)\odot(f(y)\odot f(z))
	&=G\bigl(f(x)+G(f(y)+f(z))\bigr).
\end{aligned}
\]

$\boldsymbol{(\Rightarrow)}$
Suppose that $U$ is a uninorm with neutral element $e$. By Lemma~\ref{Lem4.3},
$\odot$ is associative. Hence,
\[
G(G(f(x)+f(y))+f(z))=G(f(x)+G(f(y)+f(z)))
\]
whenever $f(x),f(y),f(z)$ are all nonnegative or all nonpositive.

$\boldsymbol{(\Leftarrow)}$
Suppose that the stated identity holds. We show
that conditions \textup{(A1)}--\textup{(A6)} of Theorem~\ref{Th4.4} hold.
To establish \textup{(A1)}--\textup{(A4)}, let
$x,y,z\in L$ with $x\le y$. Since $f$ is increasing, $f(x)\le f(y)$.

For conditions \textup{(A1)} and \textup{(A2)}, suppose that
$f(x),f(y),f(z)\le 0$ or $f(x),f(y),f(z)\ge 0$. Then
\[
f(x)+f(z)\le f(y)+f(z).
\]
Since $f^{(-1)}$ is increasing, it follows that
\[
f^{(-1)}(f(x)+f(z))\le f^{(-1)}(f(y)+f(z)).
\]
Thus, conditions \textup{(A1)} and \textup{(A2)} hold.

For condition \textup{(A3)}, suppose that $f(x)<0\le f(y)$ and $f(z)>0$.
Since $f(y)\le f(y)+f(z)$, we obtain
\[
x\le y=f^{(-1)}(f(y))\le f^{(-1)}(f(y)+f(z)).
\]
Hence, condition \textup{(A3)} holds.

For condition \textup{(A4)}, suppose that $f(x)\le 0<f(y)$ and $f(z)<0$.
Since $f(x)+f(z)\le f(z)$, we have
\[
f^{(-1)}(f(x)+f(z))\le f^{(-1)}(f(z))=z.
\]
Therefore, condition \textup{(A4)} holds.

Now let $x,y,z\in L$ be arbitrary. If $f(x),f(y),f(z)<0$, the stated identity gives condition \textup{(A5)} directly.

If $f(x),f(y),f(z)>0$, then, by the observation above and the stated identity,
\[
\begin{aligned}
G(f(x)+f(y))\odot f(z)
&=G(G(f(x)+f(y))+f(z))\\
&=G(f(x)+G(f(y)+f(z)))\\
&=f(x)\odot G(f(y)+f(z)).
\end{aligned}
\]
Thus, condition \textup{(A6)} holds.

By Theorem~\ref{Th4.4}, $U$ is a uninorm on
$L$ with neutral element $e$.
\end{proof}

The following example shows that, on a finite chain, removing
condition \textup{(H1)} can strictly enlarge the class of uninorms
obtained by the construction \eqref{eq:2.2}.

\begin{example}\label{ex:chain-strict}
Let $L=\{0_L,a,e,1_L\}$ be the chain $0_L<a<e<1_L$.
Define $f\colon L\to[-\infty,+\infty]$ by the values in
Table~\ref{tab:f_ex4_8}.
\begin{table}[H]
  \centering
  \caption{The values of $f$ on $L$ in Example~\ref{ex:chain-strict}.}
  \label{tab:f_ex4_8}
  \renewcommand{\arraystretch}{1.3}
  $\begin{array}{c|cccc}
    x    & 0_L & a  & e & 1_L \\
    \hline
    f(x) & -3  & -1 & 0 & 1
  \end{array}$
\end{table}
Then $f$ is injective and increasing, and $f(e)=0$.
Since $L$ is a finite chain, the pseudo-inverse exists on
$[-\infty,+\infty]$. By \eqref{eq:2.1},
\begin{equation}\label{eq:chain-strict-pseudoinverse}
f^{(-1)}(t)=
\begin{cases}
0_L, & t\in[-\infty,-3],\\
a,   & t\in(-3,-1],\\
e,   & t\in(-1,0],\\
1_L, & t\in(0,+\infty].
\end{cases}
\end{equation}
 The operation $U$
in \eqref{eq:2.2} is given by
\begin{equation}\label{eq:chain-strict-operation}
U(x,y)=
\begin{cases}
\max\{x,y\}, & x,y\ge e,\\
\min\{x,y\}, & \text{otherwise}.
\end{cases}
\end{equation}
Its operation table is shown in Table~\ref{tab:U_ex4_8}.

\begin{table}[H]
  \centering
  \caption{ The operation $U$ on $L$ in Example~\ref{ex:chain-strict}.}  
  \label{tab:U_ex4_8}
  \renewcommand{\arraystretch}{1.3}
  $\begin{array}{c|cccc}
    U   & 0_L & a   & e   & 1_L \\
    \hline
    0_L & 0_L & 0_L & 0_L & 0_L \\
    a   & 0_L & a   & a   & a   \\
    e   & 0_L & a   & e   & 1_L \\
    1_L & 0_L & a   & 1_L & 1_L
  \end{array}$
\end{table}

Let $s,t\in\Ran(f)$ be either both nonpositive or both
nonnegative. By
\eqref{eq:chain-strict-pseudoinverse}, we have
\[
G(s+t)=
\begin{cases}
\min\{s,t\}, & s,t\le 0,\\
\max\{s,t\}, & s,t\ge 0.
\end{cases}
\]
Consequently, for $x,y,z\in L$ with $f(x),f(y),f(z)\le 0$, both
$G(G(f(x)+f(y))+f(z))$ and $G(f(x)+G(f(y)+f(z)))$ are equal to
$\min\{f(x),f(y),f(z)\}$. If $f(x),f(y),f(z)\ge 0$, both are equal to
$\max\{f(x),f(y),f(z)\}$. Thus, the identity \eqref{eq:in4.6} holds in
both cases. Hence, $U$ is a uninorm on
$L$ with neutral element $e$.
However, $f(a)+f(a)=-2\in(f(0_L),f(a))$ and
$-2\notin\Ran(f)$. Therefore, $f$ does not satisfy
condition \textup{(H1)}.

We now show that $U$ cannot be obtained by
\eqref{eq:2.2} from any generator satisfying \textup{(H1)}.
Suppose that an injective increasing function
$g\colon L\to[-\infty,+\infty]$ with $g(e)=0$ satisfies
\textup{(H1)} and represents $U$ by \eqref{eq:2.2}.
Since $g(0_L)<g(a)<0$, the value $g(a)$ is finite. Moreover,
\[
2g(a)<g(a)<0<g(1_L).
\]
By \textup{(H1)}, either $2g(a)\in\Ran(g)$ or
$2g(a)<g(0_L)$. In the first case, $g^{-1}(2g(a))\ne a$; in the second,
$g^{(-1)}(2g(a))=0_L\ne a$. Both cases contradict $U(a,a)=a$. Thus, $U$
cannot be obtained by the construction \eqref{eq:2.2} from a generator
satisfying \textup{(H1)}. 

Since the pseudo-inverse of every injective
increasing function on this finite chain exists on $[-\infty,+\infty]$,
the class of uninorms on $L$ with neutral element $e$ covered by
Theorem~\ref{in4.6} properly contains the class covered by
Theorem~\ref{Th3.1}.
\end{example}

\begin{remark}
Let $L=[0,1]$ and $e\in(0,1)$, and let
$f:[0,1]\to[-\infty,+\infty]$ be an injective increasing function
with $f(e)=0$. Since $[0,1]$ is a complete lattice, the pseudo-inverse
$f^{(-1)}$ defined by \eqref{eq:2.1} exists on
$[-\infty,+\infty]$. Hence, by Theorem~\ref{in4.6}, the operation $U$
defined by \eqref{eq:2.2} is a uninorm if and only if the identity
\eqref{eq:in4.6} holds whenever $x,y,z\in[0,e]$ or $x,y,z\in[e,1]$.

Moreover, if $x$ and $y$ lie on opposite sides of $e$, then
\[
U(x,y)=\min\{x,y\}.
\]
Consequently, whenever $U$ is a uninorm, it belongs to the class
$\mathcal{U}_{\min}$ \cite{FodorDeBaets2002}.
\end{remark}

\end{document}